\documentclass[%
 aps,
 pre,
 reprint,
 superscriptaddress,
 longbibliography,
 floatfix
]{revtex4-2}
\usepackage[utf8]{inputenc}
\usepackage{graphicx}
\usepackage{dcolumn}
\usepackage{bm}
\usepackage{amsmath}
\usepackage{amssymb}
\usepackage[colorlinks=true,linkcolor=blue,citecolor=blue,urlcolor=blue]{hyperref}
\usepackage{orcidlink}
\newcommand{\dks}{d_{\rm KS}}
\newcommand{\HMB}{H_{\rm MB}}
\newcommand{\HFB}{H_{\rm FB}}
\newcommand{\XXZ}{\textit{XXZ}}

\begin{document}

\title{Eigenstate thermalization and the emergence of random-matrix universality in observables: From few-body to many-body quantum systems}
\author{Shivam Mishra\,\orcidlink{0009-0000-8955-1965}}\email{shivam.2023rph01@mnnit.ac.in}
\affiliation{Department of Physics, Motilal Nehru National Institute of Technology (MNNIT), Prayagraj--211004, India}	
\begin{abstract}
	The eigenstate thermalization hypothesis (ETH) accounts for the emergence of thermal equilibrium in isolated quantum many-body systems through a characteristic structure of observable matrix elements in the energy eigenbasis. In particular, it postulates that the off-diagonal matrix elements follow random-matrix statistics. We investigate how randomness emerges among neighboring energy levels and where it breaks down. We truncate observables to narrow energy windows and study the distribution of their eigenvalues in a many-body system, a locally perturbed spin-$\frac12$ \XXZ{} chain, and in a few-body system, the Feingold--Peres model of two coupled tops. In the chaotic case, the eigenvalues repel each other, and their distribution is close to the parameter-free prediction of random-matrix theory. In the integrable case, the eigenvalue repulsion is largely absent. In wider windows, correlations between the matrix elements, as expected from the generalized ETH, grow linearly with the number of levels and lead to gradual deviations from random-matrix theory. The number of levels described by random-matrix theory increases with the Hilbert-space dimension, approximately as a power law for the chain and more slowly for the tops. Our results suggest that truncated observables are a useful probe of the ETH in both few-body and many-body systems.
\end{abstract}
\maketitle

\section{Introduction}
How isolated quantum systems approach thermal equilibrium under unitary time evolution is a fundamental question of statistical mechanics. A widely accepted answer is provided by the eigenstate thermalization hypothesis (ETH), according to which thermal behavior is encoded in the individual eigenstates of the Hamiltonian \cite{deutsch,srednicki,rigol,dalessio,borgonovi,gogolin,mori,deutsch18}. The ETH states that the matrix elements $O_{mn}=\langle m|O|n\rangle$ of an observable $O$ in the energy eigenbasis take the form \cite{srednicki99}
\begin{equation}
O_{mn}=\mathcal O(\bar E)\,\delta_{mn}+\rho^{-1/2}(\bar E)\,f(\bar E,\omega)\,R_{mn},
\label{eq:eth}
\end{equation}
where $\bar E=(E_m+E_n)/2$ is the mean energy, $\omega=|E_m-E_n|$ is the energy difference, and $\rho(\bar E)$ is the density of states. While $\mathcal O$ and $f$ are smooth functions, the $R_{mn}$ are treated as random numbers with zero mean and unit variance. The ETH ansatz has been confirmed numerically for a variety of nonintegrable lattice models \cite{santos10,steinigeweg,kim,beugeling15,mondaini,leblond19}. The fluctuations of the diagonal matrix elements decrease with the Hilbert-space dimension \cite{beugeling14}, and the fluctuation-dissipation relations implied by the ETH have been observed in nonintegrable systems after a quench \cite{khatami}. The ETH also applies to the \XXZ{} chain when its integrability is broken by a perturbation at a single site \cite{brenes,santos,mishra26}. In the integrable chain, in contrast, the ETH fails, and the behavior of the off-diagonal matrix elements at low frequencies depends on the observable \cite{brenes20}. For an integrable Bose gas, the ETH has been found to hold only in a weak sense \cite{ikeda}.

The ETH as formulated in Eq.~\eqref{eq:eth} does not specify whether the numbers $R_{mn}$ are statistically independent. If they were, an observable would be a random matrix whose envelope is given by $\rho$ and $f$. Statistical independence cannot hold for all energy differences, since the dynamics of observables requires correlations between the matrix elements \cite{foini,chan,brenes21}. The correlations between matrix elements are the subject of the generalized ETH and its connection to free probability \cite{foini,pappalardi}. Random-matrix theory (RMT) with independent matrix elements can thus only hold within a sufficiently narrow energy window. The open question is how narrow the energy window has to be.

For many-body systems, considerable progress has been made in determining the width of the window. Transport imposes an upper bound on the energy scale of genuine random-matrix behavior, which is parametrically smaller than the inverse thermalization time \cite{dymarsky}. Numerical studies of chaotic spin chains have shown that correlations persist on scales where all standard indicators of the ETH are fulfilled \cite{richter}, and that the onset of RMT behavior shifts to smaller energies as the chain length increases \cite{wang22}. A sensitive probe is the spectrum of an observable that is truncated to a narrow energy window \cite{dymarskyliu,dymarsky19,richter,pappalardi24,wang}. Below a certain width, truncated observables exhibit an emergent unitary symmetry, and their free cumulants scale as powers of the window width \cite{wang,kempa}. Moreover, Gaussian RMT statistics have been derived for small windows under the assumption that the eigenbases of the observable and the Hamiltonian are randomly oriented with respect to each other \cite{belin}. In the locally perturbed \XXZ{} chain, the spectral correlations of truncated observables follow the crossover of the energy levels from integrability to chaos \cite{mishra26}.

Quantum chaos, however, does not require many particles. Level repulsion and extended eigenstates occur in lattice models with as few as three or four particles \cite{schiulaz,zisling}, and signatures of chaos have been reported for a few bosons in a triple well \cite{wittmann}. The ETH has also been verified for a single electron coupled to phonons \cite{jansen}. Two degrees of freedom are sufficient if each of them has a large Hilbert space. A paradigmatic example is the Feingold--Peres model of two coupled tops \cite{feingold83,feingold84,feingold86}, where the size of the spins, rather than their number, controls the Hilbert-space dimension. The ETH and the truncated observables of the Feingold--Peres model have been studied recently, but the dependence of the RMT energy scale on the effective Planck constant could not be determined \cite{wang26}.

\suppressfloats[t]
\begin{figure}[t]\includegraphics[width=\columnwidth]{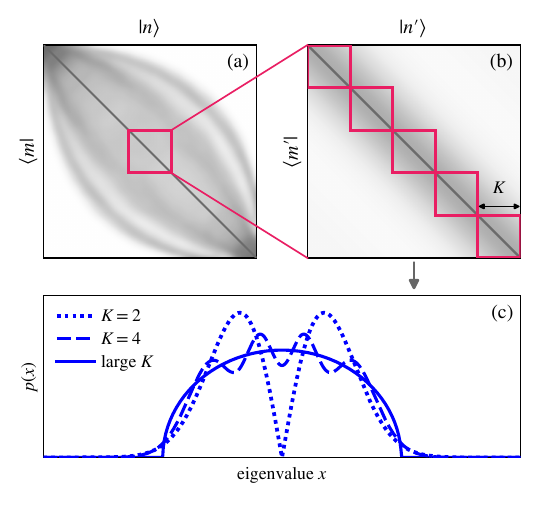}
\caption{Illustration of the approach. (a) Matrix elements $\langle m|O|n\rangle$ of an observable $O$ in the energy eigenbasis, where darker shades of gray correspond to larger off-diagonal elements. (b) Enlarged view of the center of the spectrum with eigenstates $|m'\rangle$ and $|n'\rangle$. The observable is truncated to windows of $K$ neighboring levels, i.e., to blocks along the diagonal (pink squares). (c) Random-matrix prediction for the distribution $p(x)$ of the eigenvalues of the truncated blocks. The number of maxima equals $K$ for small windows, and $p(x)$ approaches a semicircle for large $K$.}
\label{fig:scheme}
\end{figure}

In the spirit of banded random matrices \cite{wigner,casati90,feingold91,fyodorov}, most studies have examined truncated observables by gradually reducing the bandwidth, i.e., the range of energy differences that is retained, until RMT behavior emerges \cite{richter,wang22,wang,kempa}. In nonintegrable spin chains, the eigenvalue distribution of the banded observable then approaches the semicircle expected for independent matrix elements \cite{richter}. However, an approximately semicircular distribution at small bandwidth has also been found for the integrable \XXZ{} chain, although its matrix elements are not Gaussian and do not satisfy the ETH \cite{richter}. The emergence of the semicircle alone therefore does not reliably distinguish chaotic from integrable systems. Here, we proceed in the opposite direction. We start from the smallest window, which contains only two neighboring levels, and increase the number of levels. For small matrices, RMT provides a parameter-free prediction for the distribution of the eigenvalues, in which their mutual repulsion is directly visible. Two questions arise. First, do the observables of chaotic systems follow the RMT prediction for small windows? Second, up to how many neighboring levels does the RMT description apply, and how does the number of levels change when the Hilbert space grows, either because particles are added or because each constituent becomes larger?

In this paper, we study a many-body Hamiltonian $\HMB$, the spin-$\frac12$ \XXZ{} chain with a local perturbation, and a few-body Hamiltonian $\HFB$, the Feingold--Peres model, with the same methods. For both Hamiltonians, we truncate four observables to windows of $K$ neighboring levels in the center of the spectrum, as illustrated in Fig.~\ref{fig:scheme}, and consider a chaotic and an integrable case.

The new aspects of our study are the following. (a) We resolve the eigenvalue repulsion of an observable in windows of only a few levels, where two levels already distinguish the chaotic from the integrable cases considered here. (b) We measure the range of the RMT description by a number of neighboring levels, $K_{\rm c}$, instead of an energy scale, so that systems with very different densities of states can be treated alike. (c) We follow $K_{\rm c}$ along two routes to a large Hilbert space, namely adding particles and enlarging the constituents.

Our main results are as follows.
(i) For a few levels, the observables of both chaotic systems are close to the same distribution of the Gaussian orthogonal ensemble (GOE), whereas its eigenvalue repulsion is largely absent in the integrable systems.
(ii) The correlations between the matrix elements grow linearly with $K$, in line with Refs.~\cite{wang,kempa}, and define a characteristic number of levels $K_{\rm c}$. The RMT description applies to windows well below $K_{\rm c}$.
(iii) For the sizes considered, $K_{\rm c}$ grows approximately as $D^{0.6}$ with the Hilbert-space dimension $D$ of the chain but more slowly for the two tops.

The paper is organized as follows. Section~\ref{sec:model} introduces the models and observables, and Sec.~\ref{sec:levels} characterizes the chaotic and integrable cases. The truncated observables and the RMT predictions are discussed in Sec.~\ref{sec:limits}. Section~\ref{sec:obs} contains our main results, which are extended to a spin-1 chain in Sec.~\ref{sec:spin1} and summarized in Sec.~\ref{sec:sum}.

\section{Models and observables}
\label{sec:model}
We consider two paradigmatic quantum systems: a spin-$\frac12$ \XXZ{} chain with a local perturbation as a representative many-body system, and the Feingold--Peres model of two coupled tops as a few-body system. The corresponding Hamiltonians are given by
\begin{align}
\HMB&=\sum_{i=1}^{L-1}\left(\sigma^x_i\sigma^x_{i+1}+\sigma^y_i\sigma^y_{i+1}+\Delta\,\sigma^z_i\sigma^z_{i+1}\right)\nonumber\\
&\quad+h^x\sigma^x_{s}+h^z\sigma^z_{s},\label{eq:mb}\\
\HFB&=(1+\lambda)\left(J_{1z}+J_{2z}\right)+\frac{4(1-\lambda)}{j}\,J_{1x}J_{2x}.\label{eq:fb}
\end{align}

\emph{Many-body Hamiltonian.} Equation~\eqref{eq:mb} describes a spin-$\frac12$ \XXZ{} chain of $L$ sites with open boundary conditions, where $\sigma^\alpha_i$ ($\alpha=x,y,z$) are the Pauli matrices and the exchange coupling is set to unity. In the absence of the fields, the chain is integrable by the Bethe ansatz. We use $\Delta=\pi/4$ and $h^x=h^z=0.8$ for all system sizes. The perturbation acts on a single site $s$, whose position is decisive. In the middle of the chain, a single perturbed site is sufficient to break integrability and to induce chaos \cite{santos04,barisic,torres,brenes,santos,mishra26}. At the edge, in contrast, the field preserves integrability for any field direction \cite{alcaraz,sklyanin,nepomechie}. We therefore refer to $s=\lfloor L/2\rfloor$ as the \emph{chaotic} case and to $s=1$ as the \emph{integrable} case. The advantage of the locally perturbed chain is that the two cases differ only in the position of the perturbed site. The transverse field breaks the conservation of the magnetization, so that we work in the full Hilbert space of dimension $D=2^L$, with $L=8$ to $16$. For each $L$ and each case, we consider a single Hamiltonian. As observables, we choose
\begin{align}
A_1&=\sigma^z_a,\qquad A_2=\sigma^x_a,\nonumber\\
A_3&=\sigma^x_{b-1}\sigma^x_b+\sigma^y_{b-1}\sigma^y_b,\nonumber\\
A_4&=\frac1L\sum_{i=1}^{L-2}\left(\sigma^x_i\sigma^x_{i+2}+\sigma^y_i\sigma^y_{i+2}\right),
\label{eq:opA}
\end{align}
where $a=\lfloor L/4+1/2\rfloor$ and $b=L+1-a$. The observables $A_1$, $A_2$, and $A_3$ are local and do not act on the perturbed site of the chaotic chain, whereas $A_4$ is the sum of local observables.

\emph{Few-body Hamiltonian.} Equation~\eqref{eq:fb} is the Feingold--Peres model of two coupled spins of size $j$ \cite{feingold83,peres84,feingold84,feingold86}, where $J_{1\alpha}$ and $J_{2\alpha}$ are the angular-momentum operators of the two tops and $1/j$ acts as an effective Planck constant. Here, the number of bodies is fixed, and the Hilbert space grows only because each spin becomes larger. The spectrum, symmetries, and scarred eigenstates of the model have been investigated in Refs.~\cite{feingold91,fan,mondal20,mondal22}. The model is chaotic at $\lambda=0$, whereas its level spacings at $\lambda=0.75$ follow the Poisson distribution (Sec.~\ref{sec:levels}). We refer to $\lambda=0$ as the \emph{chaotic} case and to $\lambda=0.75$ as the \emph{integrable} case, as in Ref.~\cite{wang26}, although the model is not exactly integrable at $\lambda=0.75$. We restrict the analysis to the sector that is even under the exchange of the two spins and under $(-1)^{m_1+m_2}$, with dimension $D=(j+1)^2$. As observables, we choose
\begin{align}
B_1&=\frac{J_{1z}+J_{2z}}{j},\qquad B_2=\frac{J_{1x}^2+J_{2x}^2}{j^2},\nonumber\\
B_3&=\frac{J_{1z}J_{2z}}{j^2},\qquad B_4=\frac{J_{1y}J_{2y}}{j^2}.
\label{eq:opB}
\end{align}
Here, $B_1$ and $B_2$ are sums of one-spin operators, whereas $B_3$ and $B_4$ are two-spin products. The factors $1/j$ and $1/j^2$ keep the observables bounded as $j$ increases.

For each Hamiltonian, we focus on the four observables above, which include local operators as well as sums and products that act on the whole system. Unless stated otherwise, the results are obtained by full exact diagonalization, for the tops with five values of $\lambda$ within $\pm0.05$ of the given one.

\section{Level statistics and neighboring eigenstates}
\label{sec:levels}
\begin{figure}[t]\includegraphics[width=\columnwidth]{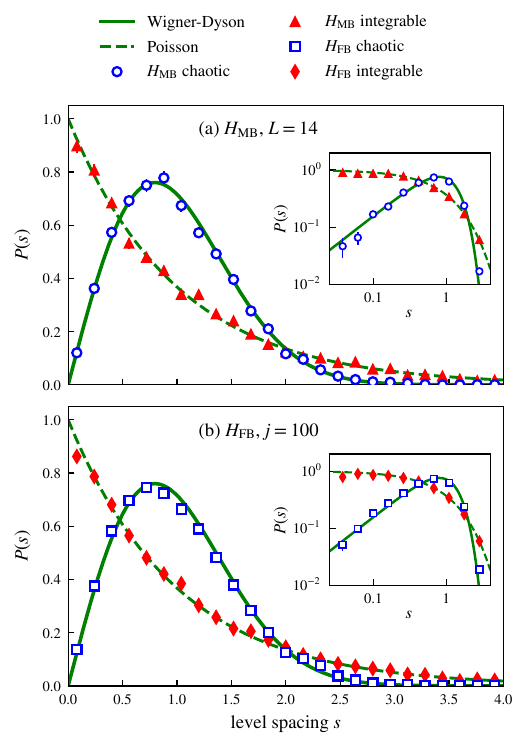}
\caption{Nearest-neighbor level-spacing distribution $P(s)$ for the largest system size of each Hamiltonian for which all energy levels are computed by full exact diagonalization: (a) $\HMB$ with $L=14$, $\Delta=\pi/4$, and $h^x=h^z=0.8$, and (b) $\HFB$ with $j=100$. Blue open symbols represent the chaotic case and red filled symbols the integrable case. The solid and dashed green curves are the Wigner--Dyson and Poisson distributions, respectively. The insets show the same distribution $P(s)$ on logarithmic scales, which highlights the level repulsion at small $s$.}
\label{fig:ps}
\end{figure}

We begin with the spectral statistics, which are the conventional indicator of quantum chaos. For quantum-chaotic systems with time-reversal symmetry, the nearest-neighbor spacing distribution (NNSD) is expected to be well described by the Wigner--Dyson form \cite{bohigas,casati}
\begin{equation}
P_{\rm WD}(s)=\frac{\pi}{2}\,s\,\exp\left(-\frac{\pi s^2}{4}\right),
\label{eq:wigner}
\end{equation}
where $s$ is the spacing in units of the mean level spacing. The distribution exhibits level repulsion. The levels of generic integrable systems, in contrast, are uncorrelated and follow the Poisson distribution, $P_{\rm Poi}(s)=e^{-s}$ \cite{berry}.

In Fig.~\ref{fig:ps}, we show the NNSD for the largest system sizes accessible by full exact diagonalization. In the chaotic case, both Hamiltonians are in good agreement with the Wigner--Dyson distribution. The level repulsion is clearly visible in the insets, where the same data are shown on logarithmic scales and $P(s)$ decreases linearly toward small $s$. In the integrable case, the level repulsion is absent, and $P(s)$ is close to the Poisson distribution for both Hamiltonians.

The mean adjacent-gap ratio \cite{oganesyan,atas} supports the classification into chaotic and integrable cases. For both Hamiltonians, it is close to the GOE value of $0.531$ in the chaotic case and to the Poisson value of $0.386$ in the integrable case.

\begin{figure*}[t]\includegraphics[width=\textwidth]{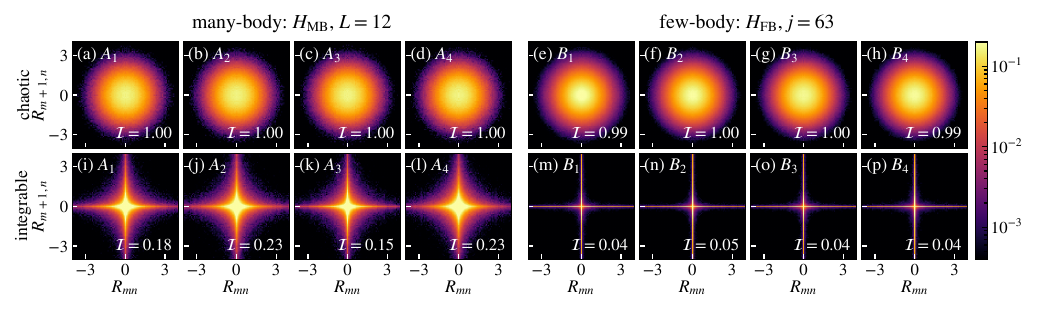}
\caption{Normalized matrix elements of neighboring eigenstates. Each point $(R_{mn},R_{m+1,n})$ belongs to one pair of neighboring eigenstates $|m\rangle$, $|m+1\rangle$ and one further eigenstate $|n\rangle$. Upper row: chaotic case. Lower row: integrable case. (a)--(d) and (i)--(l) show $A_1$ to $A_4$ for $\HMB$ with $L=12$, and (e)--(h) and (m)--(p) show $B_1$ to $B_4$ for $\HFB$ with $j=63$. Both Hamiltonians have the dimension $D=4096$. The states $|m\rangle$ are taken from the central $20\%$ of the levels, and $|n\rangle$ runs over the $200$ nearest levels on each side of the pair. Since the sign of an eigenstate is arbitrary, each point is shown with all four combinations of signs. The color represents the density of points on a logarithmic scale, which is the same in all panels. Densities above and below the color scale are shown in the brightest color and in black, respectively. The number in each panel is the isotropy $\mathcal I$ of Eq.~\eqref{eq:iso}.}
\label{fig:clouds}
\end{figure*}

As a first test, we compare the matrix elements $O_{mn}$ and $O_{m+1,n}$, which connect two neighboring eigenstates $|m\rangle$ and $|m+1\rangle$ to the same third eigenstate $|n\rangle$. For the comparison, we divide both $O_{mn}$ and $O_{m+1,n}$ by the root-mean-square (rms) size of the matrix elements at the same distance $n-m$. Since $\rho$ and $f$ in Eq.~\eqref{eq:eth} are nearly the same for the two matrix elements, the division yields the random numbers $R_{mn}$ and $R_{m+1,n}$. We choose the system sizes such that both Hamiltonians have the same Hilbert-space dimension.

If $R_{mn}$ and $R_{m+1,n}$ are independent and Gaussian, no direction in the plane $(R_{mn},R_{m+1,n})$ is preferred, and the points form a round cloud. A round cloud is indeed observed in the chaotic case for all eight observables, and the clouds of the many-body and the few-body system are almost identical [Figs.~\ref{fig:clouds}(a)--\ref{fig:clouds}(h)]. In the integrable case, in contrast, the points are concentrated along the two axes and form a cross [Figs.~\ref{fig:clouds}(i)--\ref{fig:clouds}(p)].

To quantify the shape of the clouds, we define the isotropy
\begin{equation}
\mathcal I=\frac{8\sum R_{mn}^2R_{m+1,n}^2/(R_{mn}^2+R_{m+1,n}^2)}{\sum(R_{mn}^2+R_{m+1,n}^2)},
\label{eq:iso}
\end{equation}
where the sums run over all points. A round cloud yields $\mathcal I=1$, whereas a perfect cross yields $\mathcal I=0$. The values given in Fig.~\ref{fig:clouds} are close to unity for all observables in the chaotic case but far below unity in the integrable case.

\begin{figure}[t]\includegraphics[width=\columnwidth]{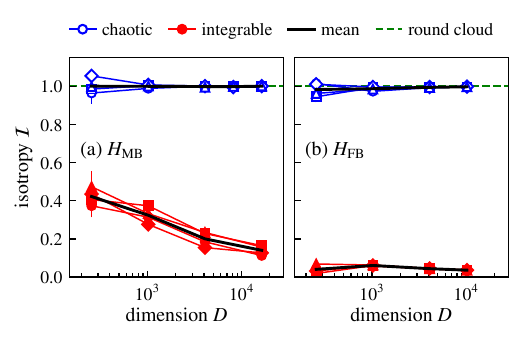}
\caption{Isotropy $\mathcal I$ of Eq.~\eqref{eq:iso} as a function of the Hilbert-space dimension $D$ for (a) $\HMB$ with $L=8$ to $14$ and (b) $\HFB$ with $j=15$ to $100$. Blue open symbols represent the chaotic case and red filled symbols the integrable case. Circles, squares, diamonds, and triangles correspond to $A_1$ to $A_4$ in (a) and to $B_1$ to $B_4$ in (b). The solid black lines are the means over the four observables, and the dashed green line marks a round cloud. The states $|n\rangle$ lie within about $5\%$ of all levels on each side of the pair. For $L\geq13$, both $|m\rangle$ and $|n\rangle$ are taken from the central $20\%$ of the levels. The error bars show the statistical error, estimated from groups of consecutive states $|m\rangle$ in (a) and from the different values of $\lambda$ in (b).}
\label{fig:isosize}
\end{figure}

Figure~\ref{fig:isosize} shows how the isotropy depends on system size. In the chaotic case, $\mathcal I$ approaches unity in both systems, and the isotropy alone can therefore not distinguish them. In the integrable case, on the other hand, $\mathcal I$ stays well below unity for all sizes considered. For the chain, it decreases with $L$, i.e., the cross becomes sharper as the system grows, whereas it remains small without a clear trend for the tops.

The cross is consistent with the broad, strongly non-Gaussian distribution of the matrix elements known from integrable spin chains \cite{brenes,leblond19,leblond20}. If most matrix elements are very small and only a few are large, two of them are rarely large at the same time, and the points lie close to the axes.

We emphasize that the cross is consistent with integrability and clearly separates the two cases, but it does not prove integrability. In fact, it also appears for the tops with $\lambda=0.75$, which are not exactly integrable. Conversely, $\mathcal I=1$ does not exclude correlations among several matrix elements, which we examine in the following by means of truncated observables.

\section{Truncated observables and random-matrix theory}
\label{sec:limits}
According to the ETH ansatz in Eq.~\eqref{eq:eth}, the matrix elements of an observable consist of a smooth diagonal part $\mathcal O(\bar E)$ and a fluctuating part $\rho^{-1/2}(\bar E)\,f(\bar E,\omega)\,R_{mn}$. Within a sufficiently narrow energy window, $\rho$ and $f$ are approximately constant, and the fluctuations are governed by the numbers $R_{mn}$ alone. If the $R_{mn}$ are independent Gaussian numbers, an observable truncated to the window is a random matrix, and its eigenvalues follow the RMT prediction.

To isolate the fluctuating part, we consider the central $20\%$ of the energy levels, where the density of states is almost flat, and subtract the smooth part $\mathcal O(\bar E)$ from the diagonal matrix elements. We then truncate the observable to diagonal blocks of $K$ consecutive eigenstates. Neighboring blocks are shifted by one level and hence overlap. After removing the trace of each block, we compute its $K$ eigenvalues and divide them by their rms value over all blocks of the same Hamiltonian. The distribution of the scaled eigenvalues $x$ is denoted by $p(x)$. Unless stated otherwise, we use $K=4$.

Random-matrix ensembles were originally introduced to describe complex energy spectra \cite{wigner,dyson,guhr,haake} and were later extended to further symmetry classes \cite{altland}. Here, we apply the same idea to the truncated observables, which are small real symmetric matrices. For a traceless GOE block with off-diagonal variance one and diagonal variance two, the eigenvalues $\lambda_1,\dots,\lambda_K$ have the joint distribution
\begin{equation}
p(\lambda_1,\dots,\lambda_K)\propto\prod_{i<j}|\lambda_i-\lambda_j|\;e^{-\sum_i \lambda_i^2/4}\;\delta\Big(\sum_i \lambda_i\Big),
\label{eq:joint}
\end{equation}
where the $\lambda_i$ carry an index and should not be confused with the parameter $\lambda$ in Eq.~\eqref{eq:fb}. The product describes the repulsion between the eigenvalues, in full analogy to the repulsion between energy levels. For $K=2$, the distribution of the scaled eigenvalue has the closed form
\begin{equation}
p_{\rm GOE}(x)=|x|\,e^{-x^2},
\label{eq:k2}
\end{equation}
which is normalized, vanishes at $x=0$, and contains no free parameter. For $K=4$, the distribution exhibits four maxima, one for each eigenvalue, and we obtain it by sampling.

To quantify the agreement with RMT, we use the Kolmogorov--Smirnov distance $\dks$, i.e., the maximum difference between the cumulative distributions of the data and of GOE blocks treated in the same way.

The situation is different in integrable systems. There, most off-diagonal matrix elements between neighboring levels are strongly suppressed, and the diagonal elements can dominate a block, as in the Rosenzweig--Porter ensemble \cite{rosenzweig}. The eigenvalues of the block then hardly repel each other, and $p(x)$ is determined by the distribution of the diagonal elements, which depends on the observable.

\begin{figure}[t]\includegraphics[width=\columnwidth]{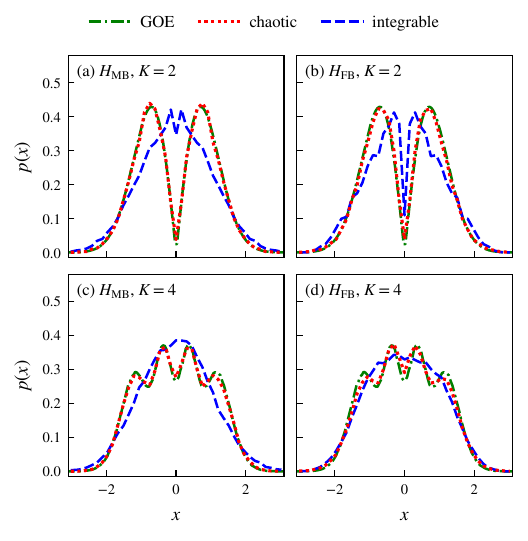}
\caption{Eigenvalue distribution $p(x)$ of the truncated observables, pooled over the four observables, for $\HMB$ with $L=14$ (left) and $\HFB$ with $j=100$ (right). The upper row shows $K=2$ together with Eq.~\eqref{eq:k2} (green dash-dotted curve), and the lower row shows $K=4$ together with the sampled GOE distribution. Red dotted lines represent the chaotic case and blue dashed lines the integrable case. No fitting parameter is used.}
\label{fig:limits}
\end{figure}

In Fig.~\ref{fig:limits}, we compare the GOE prediction with our numerical results. The chaotic data follow the GOE distribution in all four panels. The integrable data, in contrast, deviate from the GOE distribution for both Hamiltonians. The two cases are separated most clearly for $K=2$, where the density of the chaotic systems vanishes at $x=0$ due to the eigenvalue repulsion, while that of the integrable systems remains finite.

\section{From few-body to many-body systems}
\label{sec:obs}
\subsection{Energy-filtered random states}
\label{sec:typ}
Full exact diagonalization becomes prohibitively expensive as the system size increases. For $\HMB$ with $L=14$, all energy levels can still be computed, but not all eigenstates. For the eigenstates of $\HMB$ with $L\geq14$ and of $\HFB$ with $j=150$, we therefore use random states that are filtered in energy. Random states also underlie numerical approaches based on quantum typicality \cite{bartsch,kempa}. Here, we apply a smooth Chebyshev filter \cite{weisse} to a set of random states that is about twice as large as the number of levels in the filter window. The Hamiltonian is then diagonalized in the subspace spanned by the filtered states, which yields all eigenstates in the window. The filtering procedure is similar to polynomially filtered exact diagonalization \cite{sierant}. Spurious solutions are identified by their large residual and removed. As a test, we have compared the filtering procedure with full exact diagonalization for $\HMB$ with $L=12$. All levels in the window are recovered, and the eigenvalues of the $K=4$ blocks agree within $0.2\%$ of their rms value.

\subsection{Dependence on system size and window size}
\label{sec:size}
\begin{figure}[t]\includegraphics[width=\columnwidth]{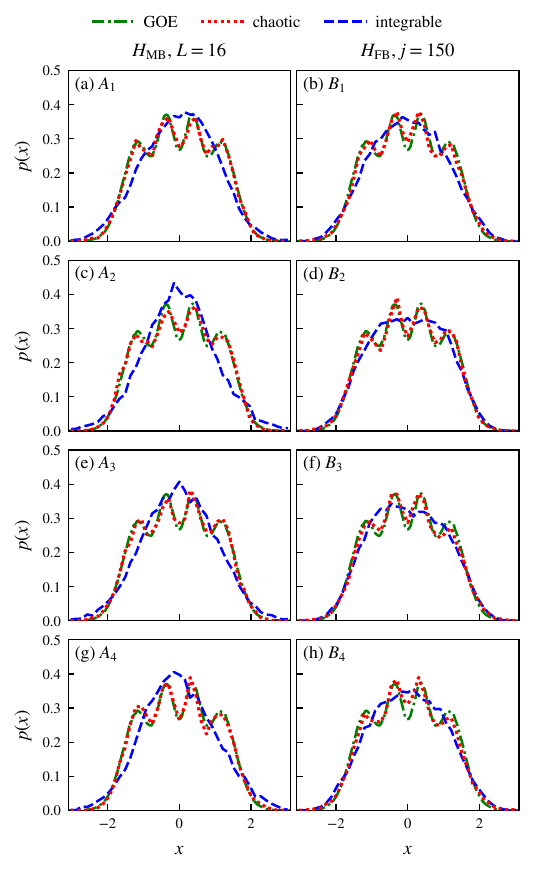}
\caption{Eigenvalue distribution $p(x)$ for $K=4$ of the four observables of each Hamiltonian. Left column: $A_1$ to $A_4$ for $\HMB$ in the full Hilbert space with $L=16$ [Eq.~\eqref{eq:opA}]. Right column: $B_1$ to $B_4$ for $\HFB$ with $j=150$ [Eq.~\eqref{eq:opB}]. The data are obtained from energy-filtered random states (Sec.~\ref{sec:typ}). Red dotted lines represent the chaotic case and blue dashed lines the integrable case. The green dash-dotted curve is the GOE prediction and is the same in every panel.}
\label{fig:all}
\end{figure}

\begin{figure}[t]\includegraphics[width=\columnwidth]{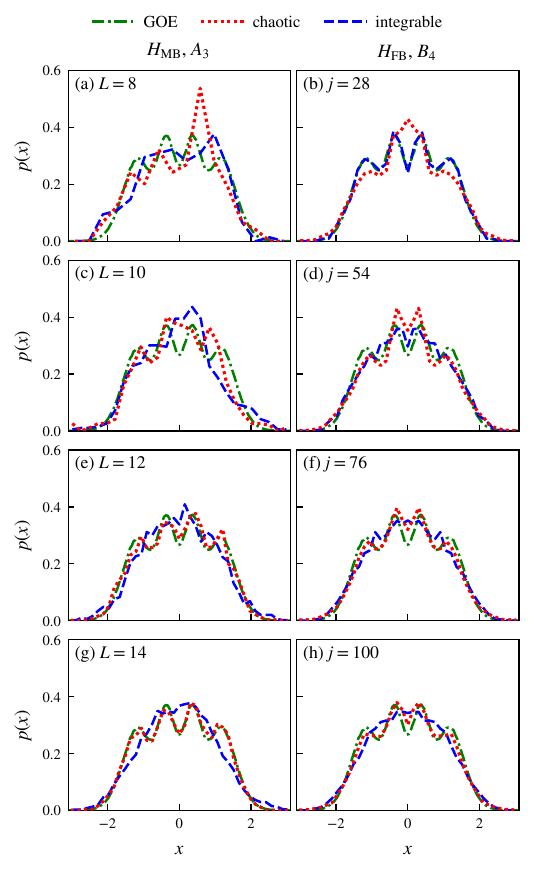}
\caption{Dependence of the eigenvalue distribution on system size. Left column: $\HMB$ in the full Hilbert space with $L=8$, $10$, $12$, and $14$, for the local observable $A_3$. Right column: $\HFB$ with $j=28$, $54$, $76$, and $100$, for the two-spin product $B_4$. In all cases, the central $20\%$ of the levels are used. Since the central range contains only a few levels for small systems, wider bins are used in (a)--(c), and the scatter is mainly statistical. Line styles are as in Fig.~\ref{fig:all}. The chaotic data (red) develop the four GOE maxima as either system grows.}
\label{fig:growth}
\end{figure}

\begin{figure*}[t]\includegraphics[width=0.8\textwidth]{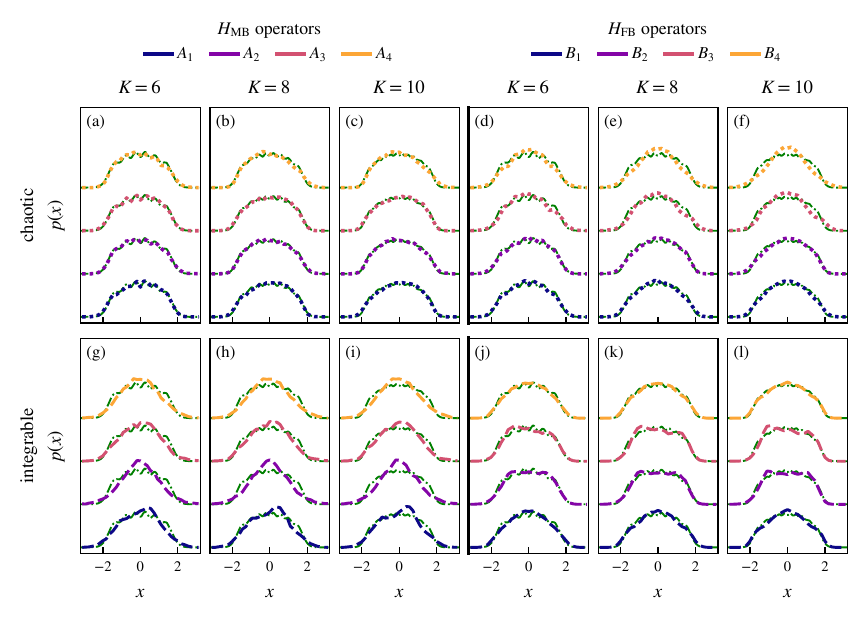}
\caption{Eigenvalue distribution $p(x)$ for larger windows of $K=6$, $8$, and $10$ levels. Upper row: chaotic case. Lower row: integrable case. (a)--(c) and (g)--(i) show $\HMB$ with $L=14$, and (d)--(f) and (j)--(l) show $\HFB$ with $j=100$. The four operators are distinguished by the color gradient given above the panels, which is the same for both Hamiltonians and both cases, and their curves are shifted upward by constants. Dotted lines represent the chaotic case and dashed lines the integrable case. The green dash-dotted curves are the GOE prediction for the same $K$.}
\label{fig:largeK}
\end{figure*}

We now turn to the individual observables. Figure~\ref{fig:all} shows their eigenvalue distributions for the largest system sizes, $\HMB$ with $L=16$ and $\HFB$ with $j=150$, which are obtained with the method of Sec.~\ref{sec:typ}. The energy windows contain about $3550$ levels in the middle of the spectrum for the chain and about $1500$ levels with $5<E<45$ for the tops. In the chaotic case, all eight observables develop the four maxima of the GOE, with distances of the order of $\dks\simeq0.01$ for both Hamiltonians. Interestingly, the four maxima emerge irrespective of the nature of the observable, i.e., for the local observables as well as for the sum $A_4$ in the chain, and for the one-spin sums and the two-spin products in the tops. In the integrable case, in contrast, none of the observables develops the four maxima. We emphasize, however, that the distance alone is not a sensitive criterion for $K=4$, since even the integrable chain is only $\dks\simeq0.04$ away from the GOE. The apparent similarity to the GOE for $K=4$ is discussed in Sec.~\ref{sec:regular}.

A natural question is how the GOE behavior emerges as the systems grow. To answer it, we increase the chain length $L$ for $\HMB$ and the spin size $j$ for $\HFB$. Figure~\ref{fig:growth} shows the resulting distributions for one observable of each Hamiltonian. For the shortest chaotic chains, only a few levels are available, and the data fluctuate strongly around the GOE curve. The four maxima of $A_3$ develop as $L$ increases. For the chaotic tops, $B_4$ deviates from the GOE for small $j$ and approaches it as $j$ increases. In the integrable systems, on the other hand, the maxima are absent for the larger sizes. The agreement of the integrable tops with the GOE for $j=28$ is accidental (Sec.~\ref{sec:regular}) and disappears as $j$ increases.

We next increase the window size. Figure~\ref{fig:largeK} shows $p(x)$ for $K=6$, $8$, and $10$. For $K=6$, the GOE distribution still has six maxima, but the outer two are weak. For $K=8$ and $10$, they turn into shoulders, and the distribution gradually approaches a broad and nearly smooth curve. In the chaotic systems, the observables still follow the GOE curve approximately, but the deviations grow with the window size. For the tops, the growth is strongest for $B_3$ and $B_4$. The origin of the deviations is examined in the following.

\subsection{Scaling analysis}
\label{sec:scaling}
\begin{figure}[t]\includegraphics[width=\columnwidth]{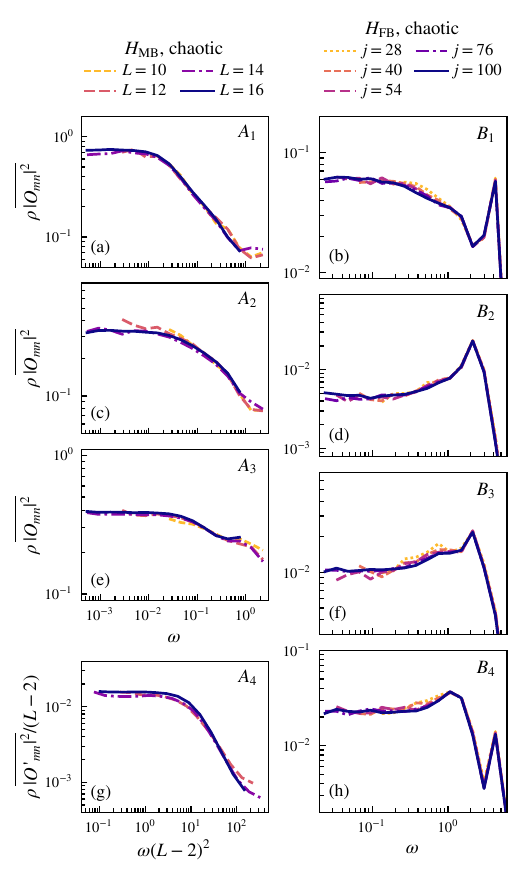}
\caption{Scaling collapse of the off-diagonal matrix elements in the chaotic case. Shown is the average of $|O_{mn}|^2$ over pairs of levels with the energy difference $\omega$, multiplied by the density of states $\rho$, for $\HMB$ with $L=10$ to $16$ (left) and $\HFB$ with $j=28$ to $100$ (right). In (e), $|O_{mn}|^2$ is also averaged over all bonds. In (g), $O'=LA_4/(L-2)$ is used, and only $L\geq12$ is shown. No fitting parameter is used.}
\label{fig:scal1}
\end{figure}

To put the dependence on system size on a quantitative footing, we first consider the size of the off-diagonal matrix elements. According to Eq.~\eqref{eq:eth},
\begin{equation}
\rho(\bar E)\,\overline{|O_{mn}|^2}=|f(\bar E,\omega)|^2 ,
\label{eq:collapse}
\end{equation}
where the bar denotes an average over pairs of levels with a similar energy difference $\omega$. If $f$ does not depend on the system size, the data for different sizes should thus collapse onto a single curve.

The results for the chaotic case are shown in Fig.~\ref{fig:scal1}. The rescaled matrix elements of all observables except $A_4$ collapse well over the entire range of $\omega$, although $D$ increases by more than one order of magnitude in both systems. For the chain, a plateau at small $\omega$ is followed by a decrease. Since the matrix elements of $A_3$ depend on the position of the bond, we average $|O_{mn}|^2$ over all bonds. For the sum $A_4$, the plateau narrows and rises as $L$ increases. The matrix elements of the locally perturbed chain at small $\omega$ indicate diffusion \cite{brenes20}, which suggests the variable $\omega L^2$. Since $A_4$ contains $L-2$ terms, we use $L-2$ instead of $L$ and $O'=LA_4/(L-2)$. The data then approximately collapse for $L\geq12$, with the largest deviations at large $\omega$, whereas $L=10$ deviates more strongly. For the tops, even the maxima at larger $\omega$ collapse.

\begin{figure}[t]\includegraphics[width=\columnwidth]{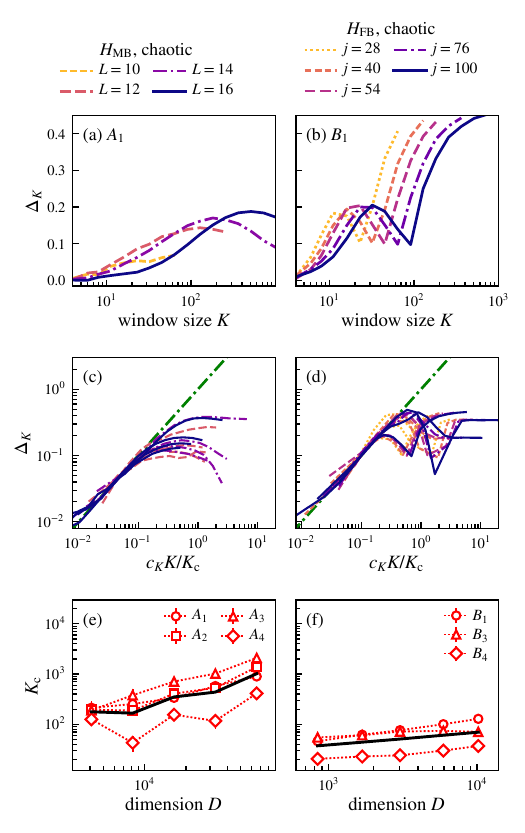}
\caption{Scaling of the correlations between matrix elements in the chaotic case, for $\HMB$ (left) and $\HFB$ (right). (a), (b) Correlation excess $\Delta_K$ from Eq.~\eqref{eq:excess} as a function of the window size $K$ for one observable. (c), (d) $\Delta_K$ for all observables as a function of the rescaled window size $c_KK/K_{\rm c}$, with $L\geq12$ in (c). Values that are not significantly larger than zero are omitted. The green dash-dotted line is Eq.~\eqref{eq:linear}. (e), (f) Number of levels $K_{\rm c}$ as a function of the Hilbert-space dimension, including $L=13$ and $15$. The solid black line is the geometric mean over the observables. $B_2$ is omitted in (d) and (f), since its $\Delta_K$ remains close to zero.}
\label{fig:scal2}
\end{figure}

The collapse in Fig.~\ref{fig:scal1} concerns only the size of the matrix elements. It does not reveal whether they are correlated, although the correlations limit the window size $K$ for which the truncated observable is described by RMT. To quantify them, we consider the normalized fourth moment $r_K=K\langle{\rm Tr}\,\tilde O^4\rangle/\langle{\rm Tr}\,\tilde O^2\rangle^2$, where $\tilde O$ is the traceless block of $K$ levels and the average is taken over all windows. To isolate the correlations, we compare it with the value $r_K^{\pm}$ obtained after multiplying each matrix element by a random sign \cite{richter},
\begin{equation}
\Delta_K=\frac{r_K}{r_K^{\pm}}-1 .
\label{eq:excess}
\end{equation}
The random signs preserve the size of all matrix elements but destroy the correlations between them. Hence, any nonzero value of $\Delta_K$ is due to correlations, and $\Delta_K=0$ for the GOE.

The expected dependence on $K$ follows from the generalized ETH \cite{foini,pappalardi}, in which products of four matrix elements with distinct indices have the average $\overline{O_{ij}O_{jk}O_{kl}O_{li}}=\rho^{-3}F_4$. For windows in which $f$ and $F_4$ are constant, the Gaussian part contributes $2(Kf^2/\rho)^2$ to $\langle{\rm Tr}\,\tilde O^4\rangle/K$, and the correlations contribute $K^3F_4/\rho^3$. The excess is then given by
\begin{equation}
\Delta_K=\frac{c_K K}{K_{\rm c}},\qquad K_{\rm c}=\frac{2\rho f^4}{F_4} .
\label{eq:linear}
\end{equation}
For large $K$, the linear law is equivalent to the scaling of the fourth free cumulant with the third power of the window width \cite{wang,kempa}. The factor $c_K$ accounts for the finite window size and the removed trace. We calculate it exactly for correlations that are invariant under orthogonal transformations within the window. It is small for a few levels, e.g., $c_4\simeq0.17$, and approaches unity for large $K$. Physically, $K_{\rm c}$ sets the scale on which RMT breaks down: The correlations are negligible for $K\ll K_{\rm c}$ and become important as $K$ approaches $K_{\rm c}$. The number $K_{\rm c}$ corresponds to the energy scale $E_{\rm c}=K_{\rm c}/\rho$.

Figures~\ref{fig:scal2}(a) and \ref{fig:scal2}(b) show $\Delta_K$ for one observable of each Hamiltonian. In both cases, $\Delta_K$ first increases with $K$, and the increase shifts to larger windows as the systems grow, strongly for the chain and only moderately for the tops. We determine $K_{\rm c}$ from a linear fit at small $\Delta_K$, i.e., $\Delta_K\lesssim0.05$ for the chain and $0.1$ for the tops, using at least three window sizes. For $L=10$, the number of levels is too small to determine $K_{\rm c}$. When $K$ is measured in units of $K_{\rm c}$, the data approximately follow the linear law of Eq.~\eqref{eq:linear} up to $\Delta_K\simeq0.1$ [Figs.~\ref{fig:scal2}(c) and \ref{fig:scal2}(d)]. The onset of the correlations thus has the same form in both Hamiltonians and is controlled by a single number. For larger windows, $f$ and $F_4$ are no longer constant, and $\Delta_K$ depends on the observable.

The dependence of $K_{\rm c}$ on the dimension is shown in Figs.~\ref{fig:scal2}(e) and \ref{fig:scal2}(f). A power-law fit $K_{\rm c}\propto D^{\beta}$ to the geometric mean over the observables yields $\beta\simeq0.6$ for the chain and a smaller exponent, $\beta\simeq0.25$, for the tops. For the individual observables, $\beta$ varies between $0.5$ and $0.8$ and between $0.1$ and $0.4$, respectively. In other words, our data indicate that more neighboring levels behave as in the GOE when the many-body system is enlarged, whereas the effect of the system size is weaker when the spins of the few-body system are enlarged. Since the density of states increases approximately as $D/\sqrt L$ for the chain and as $D^{1/2}$ for the tops, $K_{\rm c}$ grows more slowly than $\rho$ in both systems. The energy scale $E_{\rm c}$ hence decreases with system size, although $f$ hardly changes for most observables. The increase of $K_{\rm c}$ is consistent with previous results for many-body systems, where the scale of genuine random-matrix behavior is smaller than the scale visible in $f$ and decreases with the chain length \cite{dymarsky,richter,wang22,wang}. 

\subsection{Limits of the random-matrix description}
\label{sec:other}
The linear growth of $\Delta_K$ implies that RMT behavior is limited to narrow energy windows \cite{dymarsky}, in accordance with the deviations in Fig.~\ref{fig:largeK}. For much wider windows, the common GOE behavior is lost, as shown for the chaotic case in the Appendix. While the distributions of the chain deviate only moderately from the GOE, those of the tops depend strongly on the observable and are therefore not universal. A deviation is expected, since the variance of the matrix elements depends on $\omega$ within a wide window through $f(\bar E,\omega)$ in Eq.~\eqref{eq:eth}, so that the truncated observable is no longer described by a single GOE. The breakdown for wide windows is consistent with the bound of Ref.~\cite{dymarsky} and with the criteria for the onset of RMT universality in Refs.~\cite{wang,kempa}, which require a sufficiently narrow window.

\subsection{Integrable systems}
\label{sec:regular}
We finally discuss the integrable systems in more detail. For $K=2$, their eigenvalue distribution remains finite at $x=0$ [Figs.~\ref{fig:limits}(a) and \ref{fig:limits}(b)]. Since the eigenvalues of a traceless block of two levels vanish only if both its diagonal and its off-diagonal elements vanish, the finite density indicates that the off-diagonal elements are often negligible. The eigenvalue distributions of the integrable systems thus mainly reflect the diagonal matrix elements, and the repulsion between the eigenvalues is absent or weak. For the tops, a minimum at $x=0$ is still visible, but it is much narrower than that of the GOE.

At first sight, it is therefore surprising that the observables of the integrable tops are relatively close to the GOE for $K=4$ [Fig.~\ref{fig:all}]. If the blocks are nearly diagonal, $p(x)$ is determined by the distribution of the diagonal elements $O_{mm}$ and not by the interaction between levels. The observables $B_1$ to $B_4$ are bounded, and for $K\geq4$, the GOE distribution is also effectively restricted to a finite range, so that the two shapes can be similar. For $K=2$, in contrast, the two distributions differ clearly. The comparison of the two window sizes suggests that the similarity to the GOE for $K=4$ is largely accidental.

\section{Spin-1 chain}
\label{sec:spin1}
\begin{figure*}[t]\includegraphics[width=\textwidth]{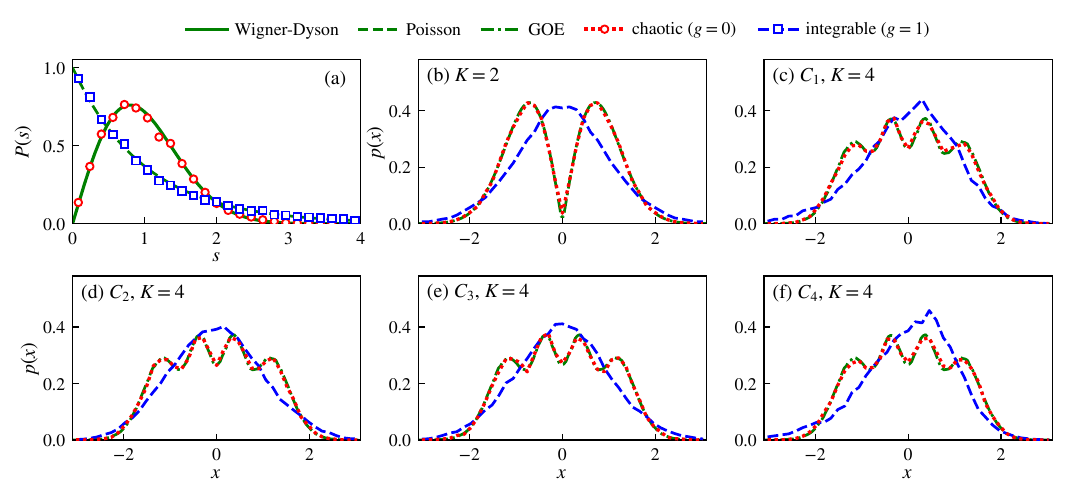}
\caption{Spin-1 \XXZ{} chain of Eq.~\eqref{eq:spin1} with $\Delta=0.55$ at the quantum-chaotic point $g=0$ (red dotted lines and circles) and at the integrable point $g=1$ (blue dashed lines and squares). The data are obtained for $L=12$ and total magnetization $M=1$ and are pooled over the five momentum sectors $k=2\pi q/L$ with $q=1$ to $5$, whose dimensions are up to $D=5798$. (a) Level-spacing distribution. (b) Eigenvalue distribution pooled over the four observables for $K=2$. (c)--(f) Eigenvalue distributions of $C_1$ to $C_4$ for $K=4$. The green dash-dotted curves in (b)--(f) are the GOE predictions. No fitting parameter is used.}
\label{fig:spin1}
\end{figure*}

So far, the many-body system has been a chain of spins $\frac12$, for which chaos is induced by a single perturbed site. Do our findings rely on the local perturbation or on the small local Hilbert space? To test the generality of our results, we consider the translationally invariant spin-1 \XXZ{} chain that was recently used to illustrate quantum chaos and the ETH \cite{patil},
\begin{align}
H_1={}&-\sum_{i=1}^{L}\left(S^x_iS^x_{i+1}+S^y_iS^y_{i+1}+\Delta\,S^z_iS^z_{i+1}\right)\nonumber\\
&+g\sum_{i=1}^{L}\Big\{(\mathbf S_i\cdot\mathbf S_{i+1})^2\nonumber\\
&\quad-(\Delta-1)\big[2(S^z_i)^2-(S^z_iS^z_{i+1})^2\big]\nonumber\\
&\quad-\nu\big[(S^x_iS^x_{i+1}+S^y_iS^y_{i+1})S^z_iS^z_{i+1}+{\rm H.c.}\big]\Big\},
\label{eq:spin1}
\end{align}
where $S^\alpha_i$ are spin-1 operators, $\nu=2-\sqrt{2(1+\Delta)}$, and periodic boundary conditions are used. The parameter $g$ is denoted by $\lambda$ in Ref.~\cite{patil}. As in that work, we set $\Delta=0.55$ and compare two points. For $g=0$, Eq.~\eqref{eq:spin1} is the spin-1 \XXZ{} chain, which is quantum chaotic. For $g=1$, it is the Zamolodchikov--Fateev model, which is integrable \cite{fateev,patil}.

The Hamiltonian conserves the total magnetization $M$ and the momentum $k$. We consider $M=1$ and all momenta $k=2\pi q/L$ with $0<q<L/2$, for which no further symmetry has to be resolved. The five momentum sectors are invariant under the combination of complex conjugation in the $S^z$ basis and reflection, so that the GOE is the appropriate ensemble. We use full exact diagonalization for $L=12$ and analyze the central $20\%$ of the levels in each sector. Since only translationally invariant observables act within a momentum sector, we choose
\begin{align}
C_1&=\frac1L\sum_iS^z_iS^z_{i+1},\qquad C_2=\frac1L\sum_iS^z_iS^z_{i+2},\nonumber\\
C_3&=\frac1L\sum_i\left(S^x_iS^x_{i+2}+S^y_iS^y_{i+2}\right),\nonumber\\
C_4&=\frac1L\sum_i(S^z_i)^2,
\label{eq:opC}
\end{align}
where $C_1$ and $C_2$ are also considered in Ref.~\cite{patil}, $C_3$ is the analog of $A_4$, and $C_4$ measures the fraction of sites with $S^z_i=\pm1$. Note that $(S^z_i)^2$ is not proportional to the identity for spin $1$, in contrast to spin $\frac12$.

Figure~\ref{fig:spin1}(a) shows the NNSD, which follows the Wigner--Dyson distribution at the chaotic point and the Poisson distribution at the integrable point.

The observables reflect the difference between the two points. For $K=2$, the pooled eigenvalue distribution follows Eq.~\eqref{eq:k2} at the chaotic point, whereas the eigenvalue repulsion is absent at the integrable point [Fig.~\ref{fig:spin1}(b)]. For $K=4$, all four observables develop the GOE maxima at the chaotic point but not at the integrable point [Figs.~\ref{fig:spin1}(c)--\ref{fig:spin1}(f)].

\section{Summary}
\label{sec:sum}
We have investigated how RMT behavior emerges in the observables of a many-body and a few-body Hamiltonian, the locally perturbed \XXZ{} chain and two coupled tops. Starting from two neighboring levels and increasing the window has made both the eigenvalue repulsion and the onset of correlations directly visible. In the chaotic case, the normalized matrix elements of neighboring eigenstates are consistent with independent Gaussian numbers, whereas they deviate from a Gaussian distribution in the integrable case [Figs.~\ref{fig:clouds} and \ref{fig:isosize}]. Moreover, chaotic observables truncated to a few neighboring levels are close to the same parameter-free GOE distribution in both systems [Figs.~\ref{fig:limits} and \ref{fig:all}]. Once rescaled by the density of states, the off-diagonal matrix elements of different system sizes collapse onto common curves [Fig.~\ref{fig:scal1}]. The sum $A_4$ requires an additional diffusive rescaling and collapses only approximately for $L\geq12$. The correlations between the matrix elements follow the linear law of Eq.~\eqref{eq:linear} for all observables that exhibit a measurable effect [Fig.~\ref{fig:scal2}].

The correlations define a characteristic number of levels $K_{\rm c}$, and the RMT description applies to windows well below $K_{\rm c}$. For the sizes considered, $K_{\rm c}$ increases approximately as $D^{0.6}$ in the chain, whereas it grows more slowly in the two tops. The level-spacing distributions of the chaotic systems, in contrast, are in good agreement with the Wigner--Dyson distribution in both systems [Fig.~\ref{fig:ps}]. Our results thus suggest that the statistics of observables complement the information contained in the level statistics, similar to other probes of quantum chaos that are based on the eigenstates \cite{pandey}.

\begin{figure*}[!t]\includegraphics[width=0.93\textwidth]{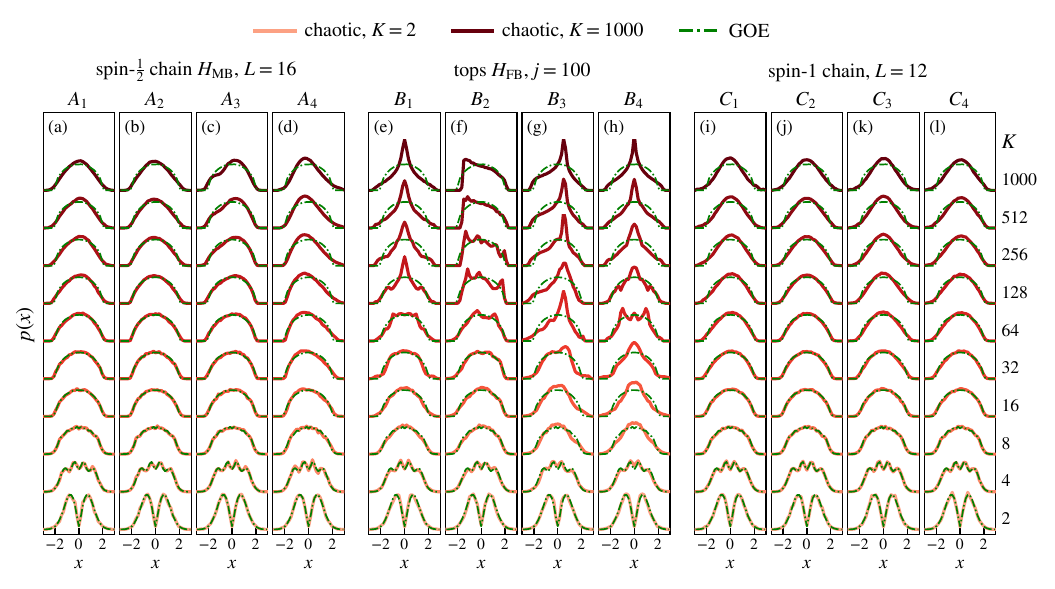}
\caption{Eigenvalue distribution $p(x)$ for ten window sizes from $K=2$ to $1000$ in the chaotic case. (a)--(d) $A_1$ to $A_4$ for $\HMB$ with $L=16$. (e)--(h) $B_1$ to $B_4$ for $\HFB$ with $j=100$. (i)--(l) $C_1$ to $C_4$ for the spin-1 chain of Eq.~\eqref{eq:spin1} with $g=0$ and $L=12$, where the blocks are formed within each of the five momentum sectors. The color changes from light to dark red with increasing window size $K$, which is given on the right, and the curves are shifted upward by constants. The green dash-dotted curves are the GOE prediction for the same $K$. For clarity, peaks higher than $0.62$ are cut off.}
\label{fig:app}
\end{figure*}

The agreement with the GOE is restricted to narrow windows. The deviations increase with the window size [Fig.~\ref{fig:largeK}], and for windows of several hundred levels, the distributions of the tops depend strongly on the observable [Fig.~\ref{fig:app}]. In the integrable systems, the eigenvalue distributions mainly reflect the diagonal matrix elements. For $K\geq4$, some distributions resemble the GOE, but the similarity is largely accidental. Windows of only two levels clearly distinguish the two cases.

Similar behavior is found in a translationally invariant spin-1 chain, where the observables are close to the GOE at a quantum-chaotic point but not at an integrable point [Fig.~\ref{fig:spin1}]. Our findings are thus not restricted to spin $\frac12$ or to a local perturbation, although further models would have to be studied to assess their generality. They are consistent with previous studies of truncated observables in many-body systems \cite{wang,belin,kempa,mishra26} and in the Feingold--Peres model \cite{wang26}.

Some limitations should be kept in mind. We have focused on four observables for each Hamiltonian, and other observables can deviate more strongly from the GOE in small systems. For the chain, we have considered one anisotropy, one type of perturbation, and a single Hamiltonian for each length. A precise exponent of $K_{\rm c}$ requires larger systems and an average over several Hamiltonians, and we have not determined $K_{\rm c}$ for the spin-1 chain. An open question is how $K_{\rm c}$ evolves as particles are added one by one, from few to many. Experiments with ultracold atoms can address few-to-many crossovers \cite{wenz} and thermalization \cite{kaufman}.

\begin{acknowledgments}
S.M. acknowledges financial support through a Senior Research Fellowship from Motilal Nehru National Institute of Technology (MNNIT) Prayagraj, India.
\end{acknowledgments}

\section*{Data availability}
The data that support the findings of the article are available from the author upon reasonable request.

\appendix*
\section{Eigenvalue distributions for different window sizes}
\label{app:windows}
Figure~\ref{fig:app} shows the full dependence of $p(x)$ on the window size for the chaotic systems. For $K=2$ and $4$, all observables follow the GOE closely. For the spin-$\frac12$ chain, the agreement persists up to $K=32$ for $A_1$, $A_2$, and $A_3$. For larger windows, the deviations grow slowly and are largest for $A_4$, whose distribution becomes asymmetric.

For the tops, deviations are visible already for $K=8$ to $16$, in particular for $B_3$ and $B_4$. For $K\geq128$, the distributions of $B_1$, $B_3$, and $B_4$ develop a sharp peak, whereas that of $B_2$ becomes asymmetric.

The results for the chaotic spin-1 chain resemble those of the spin-$\frac12$ chain, and the deviations grow slowly beyond $K\simeq32$.

\bibliography{references}

\end{document}